\documentclass[conference]{IEEEtran}
\usepackage{graphicx}
\usepackage{float}
\usepackage{algorithm}
\usepackage{algpseudocode}
\usepackage{amsmath}
\usepackage{amssymb}
\usepackage{booktabs}
\usepackage{array}
\usepackage{multirow}
\usepackage{url}
\usepackage{cite}
\usepackage{tikz}
\usepackage{microtype}
\usepackage{adjustbox}
\usepackage{makecell}
\usepackage{balance}
\usepackage{colortbl}
\usepackage{soul}
\usepackage{xcolor}
\sethlcolor{yellow}
\usepackage{titlesec}
\titlespacing{\section}{0pt}{3pt}{1pt}
\titlespacing{\subsection}{0pt}{2pt}{1pt}
\usepackage{stfloats}

\title{AutoPrepAI: Explainable Multi-Agent Data Preprocessing}

\author{
  \IEEEauthorblockN{Nada Gamal}
  \IEEEauthorblockA{\textit{Dept. of Computer Science}\\
    \textit{Faculty of Computers and AI}\\
    Cairo University, Egypt\\
    nadagamaal.08@gmail.com}
  \and
  \IEEEauthorblockN{Hassan Sherif}
  \IEEEauthorblockA{\textit{Dept. of Computer Science}\\
    \textit{Faculty of Computers and Artificial Intelligence}\\
    Cairo University, Egypt\\
    1243hassan@gmail.com}
  \and
  \IEEEauthorblockN{Zinab Mohamed}
  \IEEEauthorblockA{\textit{Dept. of Computer Science}\\
    \textit{Faculty of Computers and AI}\\
    Cairo University, Egypt\\
    zinabelamir3@gmail.com}
  \and
  \IEEEauthorblockN{Maryam Hossam Eldin}
  \IEEEauthorblockA{\textit{Dept. of Computer Science}\\
    \textit{Faculty of Computers and AI}\\
    Cairo University, Egypt\\
    maryamhossam858@gmail.com}

  \and
  \IEEEauthorblockN{Mahmoud Ayman}
 \IEEEauthorblockA{\textit{Dept. of Computer Science}\\
    \textit{Faculty of Computers and AI}\\
    Cairo University, Egypt\\
    mahmoudsebeai@gmail.com}
  \and
  \IEEEauthorblockN{Mohammad El-Ramly}
  \IEEEauthorblockA{\textit{Faculty of Computers and AI}\\
    Cairo University \& University of\\
    London Branch (EUE), Egypt\\
    m.elramly@fci-cu.edu.eg}
}

\begin{document}
\emergencystretch=3em
\IEEEoverridecommandlockouts
\IEEEpubid{\makebox[\columnwidth]{  \hfill}
\hspace{\columnsep}\makebox[\columnwidth]{ }}
\maketitle
\IEEEpubidadjcol

\begin{abstract}
Data preprocessing accounts for 60--80\% of total effort in data science projects,
yet existing tools trade automation for transparency or require substantial manual effort.
AutoPrepAI bridges this gap with automation, human oversight, and explainability
across six agents covering missing values, duplicates, outliers, categorical
inconsistencies, feature selection, and engineering. A key contribution is
semantic duplicate detection via Sentence-BERT (SBERT) and Approximate Nearest Neighbor (ANN) search, recovering 83.3\% of
true near-duplicates versus 4.3\% for exact matching; multi-column matching
improves recall to 86.0\%. End-to-end evaluation on UCI Adult and Diabetes 130-US Hospitals showed dataset-dependent improvements, with statistically significant gains on Diabetes over fixed-rule preprocessing.
A survey of 32 machine learning and data science practitioners confirmed strong
reception of AutoPrepAI, with 93.8\% of them rating explainability as critical or important and 87.5\% rating the system as useful or
very useful.
\end{abstract}


\section{Introduction}
Data preprocessing is a fundamental stage in machine learning, as real-world
datasets often contain missing values, duplicates, inconsistencies, and errors
that degrade downstream reliability~\cite{zhou2024}. It can consume 60--80\%
of project time, while existing tools often trade automation
for transparency or require substantial manual effort~\cite{zhou2024},~\cite{neutatz2022}.

We propose AutoPrepAI, an explainable preprocessing framework integrating
embedding-based similarity search, statistical profiling, and LLM-assisted
reasoning in a unified, auditable architecture. It offers:

\begin{itemize}
    \item A unified multi-agent architecture with automated preprocessing, explainability, and human-in-the-loop (HITL) validation.
    \item A hybrid decision engine selecting strategies via statistical profiling and rule-based heuristics.
    \item Semantic duplicate detection via SBERT embeddings and ANN search, achieving $20{\times}$ higher recall than exact matching on WDC.
    \item Operation-level justifications and audit logs supporting reproducibility and user oversight.
    \item Practitioner feedback from 32 ML and data practitioners,
    validating the importance of explainability, human-in-the-loop
    control, and multi-mode interaction in automated preprocessing.
\end{itemize}

The rest of the paper is organized as follows: Section II reviews related work. Section III overviews AutoPrepAI. Section IV describes the architecture. Section V details the intelligent agents. Section VI discusses implementation. Section VII presents evaluation and Section VIII concludes the paper.
\section{Related Work}
\label{sec:related}

Table~\ref{tab:comparison} summarizes related tools and their features vs.\ AutoPrepAI; 
user interaction modes include Graphical User Interface (GUI) and prompt-based designs.

\textbf{Enterprise Automated Machine Learning (AutoML) platforms} such as DataRobot~\cite{datarobot_platform}
and H2O Driverless AI~\cite{h2o_driverless_ai} scope duplicate handling to
modeling hygiene, limiting explainability and user control~\cite{neutatz2022}.

\begin{table}[h]
\centering
\caption{Comparison with Existing Tools}
\label{tab:comparison}
\renewcommand{\arraystretch}{1.2}
\setlength{\tabcolsep}{4pt}
\begin{tabular}{|>{\raggedright\arraybackslash}p{0.19\columnwidth}|
                   >{\centering\arraybackslash}p{0.16\columnwidth}|
                   >{\centering\arraybackslash}p{0.14\columnwidth}|
                   >{\centering\arraybackslash}p{0.16\columnwidth}|
                   >{\centering\arraybackslash}p{0.20\columnwidth}|}
\hline
\rowcolor{gray!20}
\textbf{Feature} & \textbf{DataRobot / H2O} & \textbf{Trifacta / Alteryx} & \textbf{Numerous.ai} & \textbf{AutoPrepAI} \\
\hline
Primary Focus         & AutoML           & Data Wrangling     & Spreadsheet AI    & Data Preprocessing \\
\hline
Automation Level      & High             & Medium             & Medium            & High \\
\hline
Decision Transparency & Limited          & User-defined       & Limited           & Operation logs $+$ justifications \\
\hline
Semantic Duplicate    & Limited          & Fuzzy matching     & Not explicit      & Embedding-based \\
\hline
User Interaction      & GUI              & GUI                & Prompt-based      & Prompt $+$ checkbox $+$ automated \\
\hline
Primary Users         & ML practitioners & Data practitioners & Spreadsheet users & Technical and semi-technical \\
\hline
\end{tabular}
\end{table}

\textbf{Data wrangling tools} such as Trifacta and Alteryx~\cite{alteryx_trifacta}
support fuzzy string matching but not semantic equivalence between records.

\textbf{AI-assisted tools} such as Numerous.ai~\cite{numerousai2024} enable
natural-language interactions but lack formalized duplicate-detection policies
and benchmark-based evaluation.

None of these approaches treats duplicate detection as a semantic reasoning
problem. Recent work has explored LLM-enhanced pipelines as an alternative:
Zhou et al.~\cite{zhou2026} survey LLM-based data preparation systems, while
Shimgekar et al.~\cite{shimgekar2025} demonstrate an agentic medical-data
pipeline with high interpretability, though without a human-in-the-loop (HITL)
component. LLM-based approaches remain limited by hallucination, inconsistent
outputs, and scalability costs in large-scale pairwise matching.

AutoPrepAI addresses these gaps with a hybrid design: rule-based routing
for deterministic tasks and LLM reasoning scoped to semantic
interpretation, combining SBERT + an IVFFlat FAISS (Facebook AI Similarity Search) index matching with auditable logs and
human-in-the-loop validation. The importance of explainability and
human-in-the-loop control in preprocessing tools is further supported by
practitioners' survey results presented in Section~\ref{sec:eval}.
\section{AutoPrepAI Overview}
\label{sec:system}

AutoPrepAI integrates data profiling, automated decision-making, multi-modal
user interaction, and explainable operation logging.

\subsection{System Overview}

The system begins with \textit{data profiling} to analyze dataset properties, after which the \textit{decision engine} selects preprocessing strategies per agent.

\subsection{Decision Engine}
The decision engine maps profiling-derived characteristics to preprocessing
strategies via a rule-based hierarchy grounded in established best
practices~\cite{mumuni2024survey,zhou2024}, ensuring transparent and
reproducible strategy selection (Table~\ref{tab:decision}).

\begin{table}[h]
\centering
\caption{Decision Engine Strategy Selection Rules}
\label{tab:decision}
\renewcommand{\arraystretch}{1.2}
\setlength{\tabcolsep}{4pt}
\begin{tabular}{|>{\bfseries\raggedright\arraybackslash}p{0.16\columnwidth}|
                   >{\raggedright\arraybackslash}p{0.43\columnwidth}|
                   >{\raggedright\arraybackslash}p{0.29\columnwidth}|}
\hline
\rowcolor{gray!20}
\textbf{Agent} & \textbf{Condition} & \textbf{Strategy} \\
\hline
Outlier Filtering
  & $\bullet$ Approximately normal (skewness $< 0.5$) & $-$ Z-score \\
  & $\bullet$ Moderately skewed ($0.5$--$2.0$)        & $-$ IQR \\
  & $\bullet$ Highly skewed / multimodal / high-dim   & $-$ Isolation Forest \\
\hline
Missing Value
  & $\bullet$ Skewness $< 0.5$ and low missingness    & $-$ Mean imputation \\
  & $\bullet$ Skewness $\geq 0.5$                     & $-$ Median imputation \\
  & $\bullet$ MAR (dependent missingness)             & $-$ KNN imputation \\
  & $\bullet$ MNAR or high missingness ($> 40\%$)     & $-$ Flag / Drop \\
\hline

Duplicate 
  & $\bullet$ Always                    & $-$ Exact-match (hash) \\ 
Detection
  & $\bullet$ Free-text columns present & $-$ SBERT semantic \\

\hline
Inconsistency
  & $\bullet$ Finite categorical value set            & $-$ Rule-based norm \\
  & $\bullet$ Open-domain or high variation           & $-$ LLM canon ($T{=}0$) \\
  & $\bullet$ LLM output $\notin V$ or conf $< \delta$ & $-$ Retain original \\
\hline
\end{tabular}
\end{table}

\subsection{System Workflow}
\begin{figure}[!ht]
  \centering
  \includegraphics[width=0.75\linewidth]{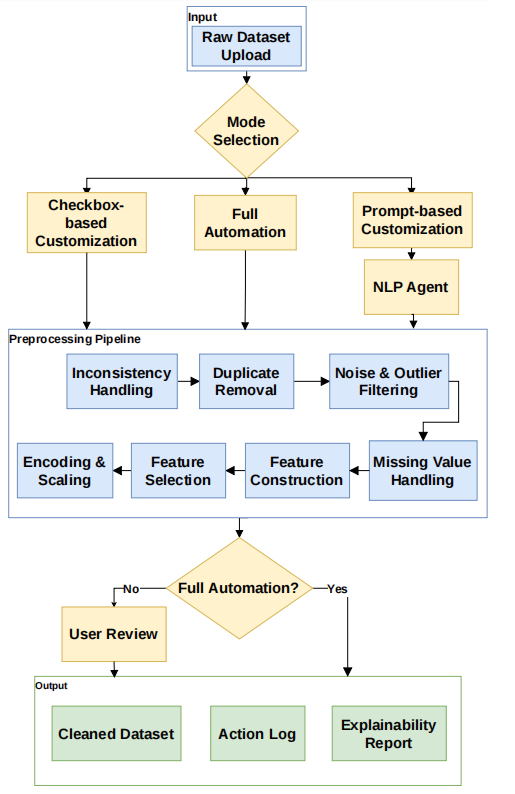}
  \caption{AutoPrepAI system workflow diagram.}
  \label{fig:workflow}
\end{figure}

As shown in Fig.~\ref{fig:workflow}, AutoPrepAI starts with dataset upload and
mode selection. Full automation executes all agents sequentially; prompt-based
and checkbox-guided modes use user input to configure the pipeline. All modes
produce a cleaned dataset with logs and explanations. Agent order follows preprocessing dependencies: standardization, duplicate removal, outlier filtering, missing-value handling, then feature construction and selection. Each
operation records its action, affected features, timestamp, and
justification~\cite{adadi2018xai}.

\section{System Architecture}
\label{sec:arch}

\begin{figure}[!ht]
  \centering
  \includegraphics[width=\linewidth]{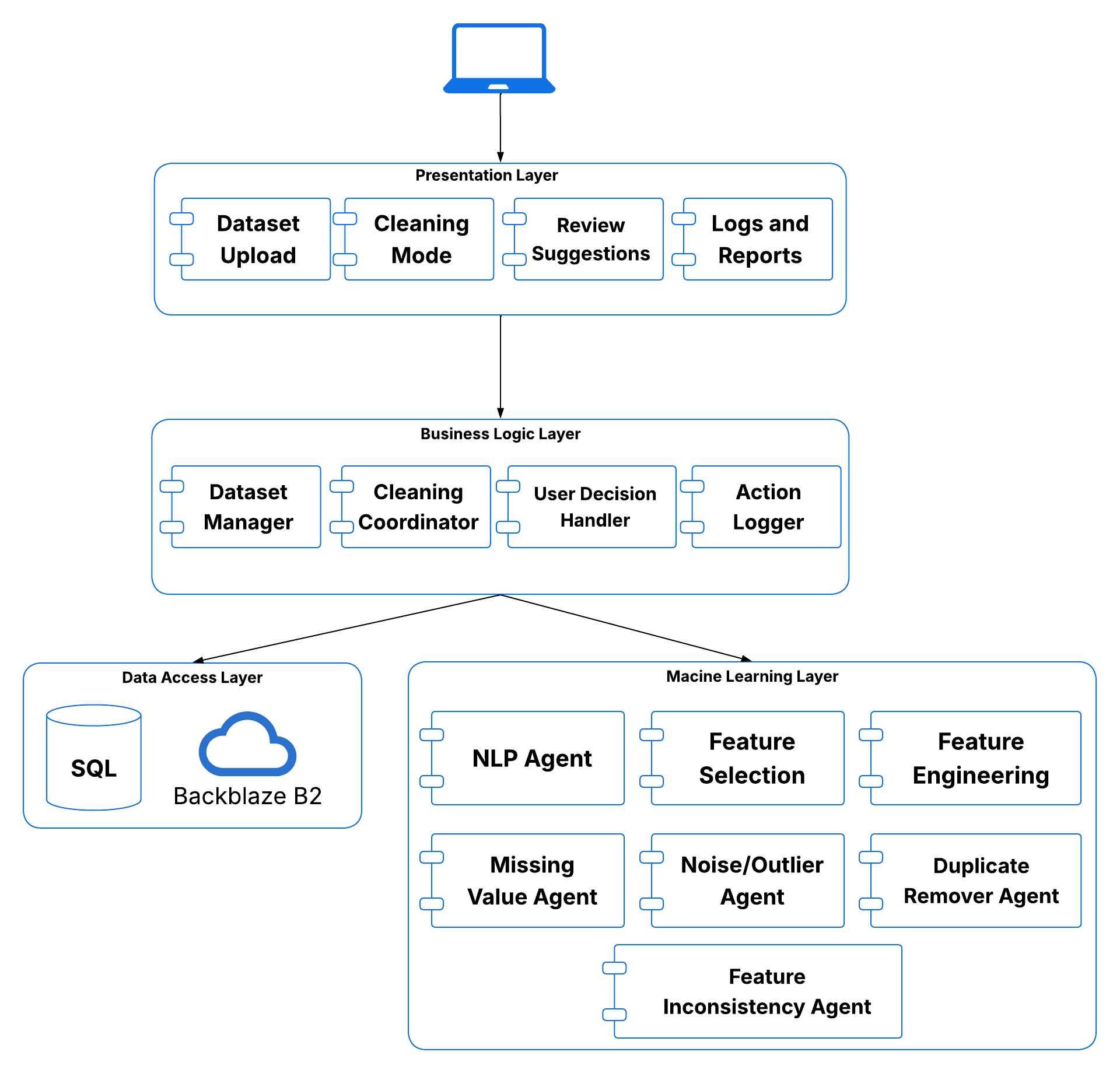}
  \caption{AutoPrepAI System Architecture.}
  \label{fig:architecture}
\end{figure}

AutoPrepAI follows a four-layer architecture (Fig.~\ref{fig:architecture}):
the \textbf{Presentation Layer} provides a chat-based interface for upload,
mode selection, and log review; the \textbf{Business Logic Layer} coordinates
agents, decisions, and logging; the \textbf{Data Access Layer} manages
PostgreSQL metadata and Backblaze B2 storage; and the \textbf{ML Layer}
contains the six agents and the Natural Language Processing (NLP) orchestration agent.

\noindent\textbf{Scalability and Cost Management.}
LLM API calls are optimized via three strategies:
(1)~\textbf{Deduplicated Prompting} --- Instead of sending all $N$ dataset rows to the LLM, the system processes only the set of unique values $V$, reducing API costs and time complexity from $O(N)$ to $O(|V|)$;
(2)~\textbf{Batching} --- Grouping inputs up to the context window limit minimizes HTTP latency and token overhead;
(3)~\textbf{Parallel Execution} --- Asynchronous thread pools execute deterministic agents concurrently, preventing slow LLM responses from blocking fast rule-based operations.

\section{Intelligent Agents}
\label{sec:agents}
Each agent maps dataset-derived states to preprocessing actions and records
feedback for validation.

\noindent\textbf{1. Feature Inconsistency and Standardization Agent:}
Separates numerical and categorical attributes; categorical values are
clustered by similarity (case, spacing, punctuation, abbreviations).
Low-risk variations are standardized deterministically; ambiguous clusters
are resolved via LLM canonicalization at $T{=}0.0$. Proposals failing the
validation layer are rejected and the original value retained, reducing
hallucinations (Tables~\ref{tab:inconsistency_config},~\ref{tab:rejection_examples};
``?'' denotes missing or unknown values).

\begin{table}[h]
\centering
\caption{Feature Inconsistency Agent Configuration on UCI Adult}
\label{tab:inconsistency_config}
\renewcommand{\arraystretch}{1.2}
\setlength{\tabcolsep}{4pt}
\begin{tabular}{|>{\raggedright\arraybackslash}p{0.26\columnwidth}|
                   >{\centering\arraybackslash}p{0.13\columnwidth}|
                   >{\centering\arraybackslash}p{0.16\columnwidth}|
                   >{\centering\arraybackslash}p{0.16\columnwidth}|
                   >{\centering\arraybackslash}p{0.13\columnwidth}|}
\hline
\rowcolor{gray!20}
\textbf{Column} & \textbf{Clusters} & \textbf{Auto} & \textbf{Ambiguous} & \textbf{LLM Calls} \\
\hline
\texttt{sex}             & 4  & 1  & 3  & 1 \\
\hline
\texttt{occupation}      & 24 & 13 & 11 & 1 \\
\hline
\texttt{income}          & 5  & 1  & 4  & 1 \\
\hline
\texttt{native\_country} & 31 & 6  & 25 & 1 \\
\hline
\rowcolor{gray!10}
\textbf{Total} & \textbf{64} & \textbf{21} & \textbf{43} & \textbf{4} \\
\hline
\end{tabular}
\end{table}

\begin{table}[h]
\centering
\caption{Example Rejected LLM Proposals (UCI Adult)}
\label{tab:rejection_examples}
\renewcommand{\arraystretch}{1.2}
\setlength{\tabcolsep}{4pt}
\begin{tabular}{|>{\centering\arraybackslash}p{0.15\columnwidth}|
                   >{\centering\arraybackslash}p{0.18\columnwidth}|
                   >{\centering\arraybackslash}p{0.27\columnwidth}|
                   >{\raggedright\arraybackslash}p{0.26\columnwidth}|}
\hline
\rowcolor{gray!20}
\textbf{Gate} & \textbf{Column} & \textbf{Value} & \textbf{Reason} \\
\hline
Confidence & \texttt{occupation} & \texttt{?} & $\hat{c} = 0.45 < \delta = 0.50$ \\
\hline
Constraint & \texttt{sex} & \texttt{Exec-managerial} & $\hat{v} \notin V$ \\
\hline
\end{tabular}
\end{table}

\noindent\textbf{2. Duplicate Detection Agent:}
Combines a hash map for exact detection with an embedding matrix
$\mathbf{E} \in \mathbb{R}^{n \times d}$ from \texttt{all-mpnet-base-v2}
for semantic similarity. Each pair $(i,j)$ is assigned \textsc{FlagExact},
\textsc{FlagSemantic} (if $s_{ij} \geq \theta$), or \textsc{Retain};
$\theta{=}0.70$ was selected via sensitivity analysis. An IVFFlat FAISS
index~\cite{johnson2021faiss} enables efficient ANN search; flagged pairs
require user confirmation before removal (Algorithm~\ref{alg:semdup}).

\begin{algorithm}[h]
\caption{Semantic Duplicate Detection via Embedding Similarity}
\label{alg:semdup}
\begin{algorithmic}[1]
\Require DataFrame $D$, text columns $C = [c_1, \ldots, c_m]$, threshold $\theta$,
         neighbors $k$, encoder $\mathcal{E}$
\Ensure Deduplicated DataFrame $D'$, duplicate pairs $P$
\State $T \gets [\ \textsc{Concat}(D[c_1][i], \ldots, D[c_m][i])\ \mid\ i \in [n]\ ]$
\State $E \gets \mathcal{E}.\textsc{Encode}(T)$; \quad $E \gets \textsc{NormalizeL2}(E)$
\State $n_c \gets \min(100,\ |E|)$
\State $\textit{index} \gets \textsc{IVFFlat}(d,\ n_c,\ \textrm{METRIC\_INNER\_PRODUCT})$
\State $\textit{index}.\textsc{Train}(E)$;\ \ $\textit{index}.\textsc{Add}(E)$
\State $\mathbf{S},\ \mathbf{I} \gets \textit{index}.\textsc{Search}(E,\ k)$
\State $P \gets \emptyset$
\For{each row $i$ and neighbor position $j$}
    \If{$\mathbf{S}[i][j] > \theta$ \textbf{and} $i < \mathbf{I}[i][j]$}
        \State $P \gets P \cup \{(i,\ \mathbf{I}[i][j],\ \mathbf{S}[i][j])\}$
    \EndIf
\EndFor
\State $R \gets \{q_2 \mid (q_1, q_2, s) \in P\}$
\State $D' \gets D.\textsc{Drop}(R).\textsc{ResetIndex}()$
\State \Return $D',\ P$
\end{algorithmic}
\end{algorithm}

\noindent\textbf{3. Noise and Outlier Filtering Agent:}
Uses skewness $\gamma$ and dimensionality $d$ to select among
\textsc{ZScore} ($\gamma < 0.5$), \textsc{IQR} ($0.5 \le \gamma \le 2.0$),
and \textsc{IsolationForest} (highly skewed, multimodal, or $d > 4$), preferred for its distribution-agnostic scalability~\cite{mumuni2024survey}. Feedback includes the anomaly
contamination ratio and downstream classification delta.

\noindent\textbf{4. Missing Value Cleaning Agent:}
Performs adaptive strategy selection by randomly masking a subset of
observed values, applying mean, median, KNN, and Multiple Imputation by Chained Equations (MICE) imputation, and
selecting the candidate with lowest reconstruction Root Mean Squared Error (RMSE). Categorical
attributes are handled separately via mode imputation. Feedback includes
reconstruction RMSE and downstream classification performance.

\noindent\textbf{5. Feature Selection Agent:}
Computes feature importance $\mathbf{w} \in \mathbb{R}^p$ via Random Forest (RF)
on the target column, retaining features with $w_j \geq \tau$ via
\texttt{SelectFromModel}. RF importance is preferred over SHapley Additive exPlanations (SHAP) for
speed at comparable accuracy: on Titanic~\cite{titanic_dataset}, RF achieves
F1~=~0.782 while halving dimensionality, versus SHAP at F1~=~0.781 with
significantly higher cost (Tables~\ref{tab:fs_comparison},~\ref{tab:feature_selection}).

\begin{table}[h]
\centering
\caption{General Comparison of Feature Selection Methods}
\label{tab:fs_comparison}
\renewcommand{\arraystretch}{1.2}
\setlength{\tabcolsep}{4pt}
\begin{tabular}{|>{\raggedright\arraybackslash}p{0.18\columnwidth}|
                   >{\raggedright\arraybackslash}p{0.20\columnwidth}|
                   >{\centering\arraybackslash}p{0.13\columnwidth}|
                   >{\centering\arraybackslash}p{0.08\columnwidth}|
                   >{\centering\arraybackslash}p{0.20\columnwidth}|}
\hline
\rowcolor{gray!20}
\textbf{Method} & \textbf{Selection Basis} & \textbf{Interactions} & \textbf{Speed} & \textbf{Interpretability} \\
\hline
RF Importance      & Impurity reduction    & \checkmark                    & Fast & Medium \\
\hline
SHAP               & Marginal contribution & \checkmark                    & Slow & High \\
\hline
L1 Selection       & Coefficient shrinkage & $\boldsymbol{\times}$         & Fast & Low \\
\hline
Mutual Information & Statistical dependency & $\boldsymbol{\times}$        & Fast & Medium \\
\hline
\end{tabular}
\end{table}

\begin{table}[h]
\centering
\caption{Feature Selection Method Comparison (Titanic)}
\label{tab:feature_selection}
\renewcommand{\arraystretch}{1.2}
\setlength{\tabcolsep}{4pt}
\begin{tabular}{|>{\raggedright\arraybackslash}p{0.34\columnwidth}|
                   >{\centering\arraybackslash}p{0.16\columnwidth}|
                   >{\centering\arraybackslash}p{0.16\columnwidth}|
                   >{\centering\arraybackslash}p{0.14\columnwidth}|}
\hline
\rowcolor{gray!20}
\textbf{Method} & \textbf{Accuracy} & \textbf{F1 Score} & \textbf{Features} \\
\hline
Baseline (All Features)                    & 0.769 & 0.768 & 10 \\
\hline
\rowcolor{blue!8}
\textbf{RF Importance} $\checkmark$        & \textbf{0.783} & \textbf{0.782} & \textbf{5} \\
\hline
SHAP                                       & 0.783 & 0.781 & 5 \\
\hline
L1 Selection                               & 0.762 & 0.761 & 8 \\
\hline
Mutual Information                         & 0.762 & 0.761 & 10 \\
\hline
\end{tabular}
\end{table}

\noindent\textbf{6. Feature Engineering Agent:}
Takes column names and a 5-row sample via Demonstrate–Search–Predict(DSPy), generating up to $N{=}5$
candidate \texttt{pandas} expressions; malformed or failed expressions are
discarded. Selective acceptance outperforms accepting all suggestions
(Table~\ref{tab:fe_ablation}), confirming the validation layer's value.

\begin{table}[h]
\centering
\caption{Feature Engineering Ablation Study (Titanic~\cite{titanic_dataset})}
\label{tab:fe_ablation}
\renewcommand{\arraystretch}{1.2}
\setlength{\tabcolsep}{4pt}
\begin{tabular}{|>{\raggedright\arraybackslash}p{0.30\columnwidth}|
                   >{\centering\arraybackslash}p{0.13\columnwidth}|
                   >{\centering\arraybackslash}p{0.10\columnwidth}|
                   >{\centering\arraybackslash}p{0.13\columnwidth}|
                   >{\centering\arraybackslash}p{0.13\columnwidth}|}
\hline
\rowcolor{gray!20}
\textbf{Configuration} & \textbf{Accuracy} & \textbf{F1} & \textbf{Features} & \textbf{Accepted} \\
\hline
Without Feat. Engineering    & 0.769 & 0.768 & 10 & --- \\
\hline
All accepted (5/5)           & 0.769 & 0.769 & 18 & 5/5 \\
\hline
\rowcolor{blue!8}
Selective accept (2/5)       & \textbf{0.783} & \textbf{0.782} & 12 & 2/5 \\
\hline
\rowcolor{gray!10}
\textbf{$\Delta$ selective vs.\ none} & +0.014 & +0.014 & +2 & --- \\
\rowcolor{gray!10}
\textbf{$\Delta$ all vs.\ none}       & +0.000 & +0.001 & +8 & --- \\
\hline
\end{tabular}
\end{table}

\section{Implementation}
\label{sec:impl}

AutoPrepAI uses a React frontend with dataset upload, mode selection,
real-time visualization, and audit log review. The backend uses FastAPI
with Pandas and Scikit-learn~\cite{zhao2021dataprep}, PostgreSQL for
metadata, and Backblaze B2 for cloud storage.

\subsection{NLP Pipeline}
User prompts are processed via DSPy~\cite{khattab2023dspy}, mapping input to
five intents: \texttt{handle\_missing}, \texttt{remove\_duplicates},
\texttt{filter\_outliers}, \texttt{resolve\_inconsistencies}, and
\texttt{select\_features}. A \texttt{ChainOfThought} classifier handles
classification; multi-action prompts are split beforehand. Column references
are resolved in a second pass, defaulting to all columns when unspecified.

\subsection{Interaction and Logging}
Every operation records affected columns, parameters, timestamps, and
plain-English justifications. Accepted LLM proposals log original and
normalized values with confidence; rejected proposals log the fallback reason.

\subsection{Explanation Examples}
\label{sec:explanation_examples}

Table~\ref{tab:explanation_examples} presents illustrative examples of
LLM-generated explanations produced by the \texttt{ExplainStep} DSPy module
(\S\ref{sec:impl}). For each preprocessing step, the system captures
metadata before and after execution (affected columns, selected strategy,
removed rows, confidence scores) and prompts the LLM to produce a
plain-English justification grounded in those observations. These
explanations are recorded in the audit log and presented to the user for
transparency.

\begin{table*}[t]
\centering
\caption{Examples of LLM-Generated Explanations for Preprocessing Steps}
\label{tab:explanation_examples}
\renewcommand{\arraystretch}{1.1}
\setlength{\tabcolsep}{3pt}
\resizebox{\textwidth}{!}{%
\begin{tabular}{|>{\raggedright\arraybackslash}p{0.07\textwidth}|
                   >{\raggedright\arraybackslash}p{0.10\textwidth}|
                   >{\raggedright\arraybackslash}p{0.30\textwidth}|
                   >{\raggedright\arraybackslash}p{0.38\textwidth}|}
\hline
\rowcolor{gray!20}
\textbf{Agent} & \textbf{Step} & \textbf{Captured Metadata} & \textbf{Generated Explanation} \\
\hline
NLP Intent
  & Intent Classification
  & \begin{tabular}[t]{@{}l@{}}
      \texttt{\small user\_command: "clean data"}\\
      \texttt{\small detected\_intents:}\\
      \texttt{\small \ remove\_duplicates,}\\
      \texttt{\small \ handle\_missing\_values}
    \end{tabular}
  & "The user requested general data cleaning. The NLP agent extracted two preprocessing intents --- duplicate removal and missing value handling --- and routes these to the corresponding downstream agents." \\
\hline
Duplicate Remover
  & Semantic Duplicate Detection
  & \begin{tabular}[t]{@{}l@{}}
      \texttt{\small method: SBERT + FAISS}\\
      \texttt{\small threshold: 0.70}\\
      \texttt{\small dupes\_found: 7}\\
      \texttt{\small rows\_before: 10}\\
      \texttt{\small rows\_after: 3}
    \end{tabular}
  & "Semantic duplicate detection was applied using SBERT embeddings at threshold 0.70. Of 10 input rows, 7 were flagged as near-duplicates and proposed for removal, reducing the dataset to 3 unique rows. All flagged pairs require user confirmation before deletion." \\
\hline
Missing Values
  & Adaptive Strategy Selection
  & \begin{tabular}[t]{@{}l@{}}
      \texttt{\small missing\_cols: [Age, Salary]}\\
      \texttt{\small missing\_rate: 19.9\%}\\
      \texttt{\small skewness: 0.78}\\
      \texttt{\small selected: median}\\
        \texttt{\small scores:}\\
      \texttt{\small \ mean 40.1, median 13.6,}\\
      \texttt{\small \ knn 14.2, mice inf}
    \end{tabular}
  & "The Age column had 19.9\% missing values with skewness 0.78. Four strategies were evaluated: mean (RMSE=40.1), median (RMSE=13.6), KNN (RMSE=14.2), and MICE (failed). Median was selected for lowest reconstruction error and robustness to skewness." \\
\hline
\end{tabular}%
}
\end{table*}
Explanations provide \textit{local} transparency per operation and collectively
form a \textit{global} audit trail~\cite{adadi2018xai}. When generation fails
(e.g., API rate limits), step metadata is logged directly so the audit trail
is never silent.
\section{Evaluation}
\label{sec:eval}

AutoPrepAI was evaluated at agent and pipeline levels. End-to-end evaluation
used UCI Adult and Diabetes 130-US Hospitals with downstream Random Forest
classification under three settings: raw-minimal, fixed-rule, and AutoPrepAI.

\subsection{Datasets}
Six datasets were used: \textbf{Titanic}~\cite{titanic_dataset} (891 rows)
for outlier, feature selection, and engineering evaluation;
\textbf{WDC Product Matching}~\cite{primpeli2019wdc} Computers and Cameras
categories (1,100 pairs; 300 duplicates) for duplicate detection;
\textbf{UCI Adult}~\cite{Dua2019} (48,842 rows) for inconsistency and
end-to-end evaluation; \textbf{Diabetes 130-US Hospitals}~\cite{strack2014diabetes}
for end-to-end evaluation; \textbf{Credit Card Fraud}~\cite{dalpozzolo2015creditcard}
(284,807 rows) and \textbf{Pima Indians Diabetes}~\cite{smith1988adap} (768 rows)
for outlier benchmarking.

\subsection{Baselines}

\textbf{Raw-minimal}: encoding and train-test split only.
\textbf{Fixed-rule}: deterministic preprocessing without adaptive decisions.
\textbf{AutoPrepAI}: full multi-agent pipeline. Task-specific baselines
include exact and fuzzy matching for duplicates, fixed mean/median/KNN for
missing values, SHAP/L1/MI for feature selection, and all three outlier
strategies benchmarked independently.

\subsection{Agent-level Results}

\textbf{Outlier Strategy Evaluation (Table~\ref{tab:outlier_eval}):}
All datasets exceeded $d{>}4$, so \textsc{IsolationForest} was selected
uniformly. It achieved the highest accuracy on Titanic and best Receiver Operating Characteristic Area Under the Curve (ROC-AUC) on
Credit Card Fraud, though simpler methods outperformed it on Pima Diabetes.
Outlier filtering had negligible impact on Adult ($\approx$F1 0.44), and
runtime reached 3.17\,s on Credit Card Fraud, within acceptable limits.

\begin{table}[h]
\centering
\caption{Outlier Strategy Benchmark: 5-Fold Cross-Validation (CV) RF Performance (highlighted = AutoPrepAI selection).}
\label{tab:outlier_eval}
\renewcommand{\arraystretch}{1.2}
\setlength{\tabcolsep}{3pt}
\begin{tabular}{|>{\raggedright\arraybackslash}p{0.14\columnwidth}|
                   >{\raggedright\arraybackslash}p{0.22\columnwidth}|
                   >{\centering\arraybackslash}p{0.10\columnwidth}|
                   >{\centering\arraybackslash}p{0.09\columnwidth}|
                   >{\centering\arraybackslash}p{0.08\columnwidth}|
                   >{\centering\arraybackslash}p{0.13\columnwidth}|
                   >{\centering\arraybackslash}p{0.08\columnwidth}|}
\hline
\rowcolor{gray!20}
\textbf{Dataset} & \textbf{Strategy} & \textbf{Rem.\%} & \textbf{Acc.} & \textbf{F1} & \textbf{\mbox{ROC-AUC}} & \textbf{Time} \\
\hline
\multirow{3}{*}{Titanic}
  & Z-Score         & 26.3\% & 0.712          & 0.710 & 0.728 & 0.003 \\
  & IQR             &  9.2\% & 0.685          & 0.678 & 0.736 & 0.003 \\
  & \cellcolor{blue!8}Isolation Forest & \cellcolor{blue!8}29.6\% & \cellcolor{blue!8}\textbf{0.722} & \cellcolor{blue!8}0.708 & \cellcolor{blue!8}0.723 & \cellcolor{blue!8}0.172 \\
\hline
\multirow{3}{*}{Adult}
  & Z-Score         &  8.5\% & \textbf{0.460} & \textbf{0.442} & 0.617 & 0.029 \\
  & IQR             &  5.8\% & 0.458          & 0.441          & 0.624 & 0.023 \\
  & \cellcolor{blue!8}Isolation Forest & \cellcolor{blue!8}10.7\% & \cellcolor{blue!8}0.456 & \cellcolor{blue!8}0.438 & \cellcolor{blue!8}0.603 & \cellcolor{blue!8}0.673 \\
\hline
\multirow{3}{*}{Diabetes}
  & Z-Score         & 10.4\% & \textbf{0.772} & \textbf{0.765} & 0.828          & 0.009 \\
  & IQR             &  2.2\% & 0.759          & 0.754          & \textbf{0.829} & 0.006 \\
  & \cellcolor{blue!8}Isolation Forest & \cellcolor{blue!8}16.9\% & \cellcolor{blue!8}0.770 & \cellcolor{blue!8}0.759 & \cellcolor{blue!8}0.807 & \cellcolor{blue!8}0.394 \\
\hline
\multirow{3}{*}{Credit Card}
  & Z-Score         &  5.1\% & 0.9998 & 0.9997          & 0.596          & 0.281 \\
  & IQR             &  3.7\% & 0.9997 & 0.9996          & 0.725          & 0.292 \\
  & \cellcolor{blue!8}Isolation Forest & \cellcolor{blue!8}3.5\% & \cellcolor{blue!8}0.9997 & \cellcolor{blue!8}\textbf{0.9996} & \cellcolor{blue!8}\textbf{0.743} & \cellcolor{blue!8}3.174 \\
\hline
\end{tabular}
\end{table}

\textbf{Duplicate Detection (Table~\ref{tab:dupeval}):}
Exact matching finds almost nothing (recall 0.043 on Computers, 0.003 on
Cameras). SBERT multi-column matching recovers 258/300 duplicates on Computers
($R{=}0.860$, F1$=0.485$), a $20{\times}$ recall improvement, and achieves
the best result on Cameras (F1$=0.556$, $R{=}0.740$). Remaining false
positives are same-brand variants; human confirmation prevents silent data loss.

\begin{table}[h]
\centering
\caption{Duplicate Detection on WDC Product Matching Benchmark}
\label{tab:dupeval}
\renewcommand{\arraystretch}{1.4}
\setlength{\tabcolsep}{3pt}
\begin{tabular}{|>{\centering\arraybackslash}p{0.14\columnwidth}|
                   >{\raggedright\arraybackslash}p{0.27\columnwidth}|
                   >{\centering\arraybackslash}p{0.08\columnwidth}|
                   >{\centering\arraybackslash}p{0.08\columnwidth}|
                   >{\centering\arraybackslash}p{0.08\columnwidth}|
                   >{\centering\arraybackslash}p{0.07\columnwidth}|
                   >{\centering\arraybackslash}p{0.07\columnwidth}|}
\hline
\rowcolor{gray!20}
\textbf{Category} & \textbf{Method} & \textbf{P} & \textbf{R} & \textbf{F1} & \textbf{TP} & \textbf{FN} \\
\hline
\multirow{4}{*}{Computers}
  & Exact match                      & 1.000 & 0.043 & 0.083 & 13  & 287 \\
  & Fuzzy ($\theta{=}0.80$)          & 0.218 & 0.150 & 0.178 & 45  & 255 \\
  & SBERT title ($\theta{=}0.70$)    & 0.342 & 0.833 & 0.485 & 250 & 50  \\
  & \cellcolor{blue!8}SBERT multi ($\theta{=}0.70$) & \cellcolor{blue!8}0.338 & \cellcolor{blue!8}0.860 & \cellcolor{blue!8}0.485 & \cellcolor{blue!8}258 & \cellcolor{blue!8}42 \\
\hline
\multirow{4}{*}{Cameras}
  & Exact match                      & 1.000 & 0.003 & 0.007 & 1   & 299 \\
  & Fuzzy ($\theta{=}0.80$)          & 0.412 & 0.180 & 0.251 & 54  & 246 \\
  & SBERT title ($\theta{=}0.70$)    & 0.422 & 0.620 & 0.502 & 186 & 114 \\
  & \cellcolor{blue!8}SBERT multi ($\theta{=}0.70$) & \cellcolor{blue!8}0.446 & \cellcolor{blue!8}0.740 & \cellcolor{blue!8}\textbf{0.556} & \cellcolor{blue!8}222 & \cellcolor{blue!8}78 \\
\hline
\end{tabular}
\end{table}

\textbf{Inconsistency Resolution (Table~\ref{tab:inconsistency_eval}):}
The agent achieves P=1.000, R=0.875, F1=0.933 with zero false positives on
UCI Adult, confirming the validation layer safely accepts high-confidence
mappings and falls back when uncertain.

\begin{table}[h]
\centering
\caption{Feature Inconsistency Agent Results on UCI Adult}
\label{tab:inconsistency_eval}
\renewcommand{\arraystretch}{1.2}
\setlength{\tabcolsep}{4pt}
\begin{tabular}{|>{\raggedright\arraybackslash}p{0.28\columnwidth}|
                   >{\centering\arraybackslash}p{0.09\columnwidth}|
                   >{\centering\arraybackslash}p{0.09\columnwidth}|
                   >{\centering\arraybackslash}p{0.09\columnwidth}|
                   >{\centering\arraybackslash}p{0.07\columnwidth}|
                   >{\centering\arraybackslash}p{0.07\columnwidth}|
                   >{\centering\arraybackslash}p{0.07\columnwidth}|}
\hline
\rowcolor{gray!20}
\textbf{Column} & \textbf{P} & \textbf{R} & \textbf{F1} & \textbf{TP} & \textbf{FP} & \textbf{FN} \\
\hline
\texttt{sex}             & 1.000 & 1.000 & 1.000 & 7 & 0 & 0 \\
\hline
\texttt{income}          & 1.000 & 0.800 & 0.889 & 4 & 0 & 1 \\
\hline
\texttt{occupation}      & ---   & ---   & ---   & 0 & 0 & 0 \\
\hline
\texttt{native\_country} & 1.000 & 0.750 & 0.857 & 3 & 0 & 1 \\
\hline
\rowcolor{gray!10}
\textbf{Overall} & \textbf{1.000} & \textbf{0.875} & \textbf{0.933} & \textbf{14} & \textbf{0} & \textbf{2} \\
\hline
\end{tabular}
\end{table}

\textbf{Feature Selection} and \textbf{Feature Engineering} results are
discussed in Tables~\ref{tab:feature_selection} and~\ref{tab:fe_ablation}
respectively (Section~\ref{sec:agents}).

\textbf{Missing Value Imputation (Table~\ref{tab:missing_eval}):}
The agent evaluates mean, median, KNN, and MICE via RMSE on masked samples,
showing competitive downstream performance across missingness types (Missing Completely At Random (MCAR), Missing At Random (MAR), Missing Not At Random (MNAR)).

\begin{table}[h]
\centering
\caption{Adaptive Missing Value Agent Evaluation (Titanic)}
\label{tab:missing_eval}
\renewcommand{\arraystretch}{1.2}
\setlength{\tabcolsep}{3pt}
\begin{tabular}{|>{\raggedright\arraybackslash}p{0.20\columnwidth}|
                   >{\centering\arraybackslash}p{0.09\columnwidth}|
                   >{\centering\arraybackslash}p{0.10\columnwidth}|
                   >{\centering\arraybackslash}p{0.10\columnwidth}|
                   >{\centering\arraybackslash}p{0.09\columnwidth}|
                   >{\centering\arraybackslash}p{0.08\columnwidth}|}
\hline
\rowcolor{gray!20}
\textbf{Method} & \textbf{Type} & \textbf{RMSE} & \textbf{Mean Absolute Error (MAE)} & \textbf{Acc.} & \textbf{F1} \\
\hline
Mean/Mode        & MCAR & 40.10 & 26.97 & \textbf{0.790} & \textbf{0.732} \\
Median/Mode      & MCAR & 42.91 & 21.42 & 0.783 & 0.726 \\
KNN              & MCAR & 50.69 & 23.45 & 0.762 & 0.707 \\
\rowcolor{blue!8}
AutoPrepAI       & MCAR & 40.10 & 26.97 & \textbf{0.790} & \textbf{0.732} \\
\hline
Mean/Mode        & MAR & 28.37 & 27.09 & \textbf{0.804} & \textbf{0.763} \\
Median/Mode      & MAR & 13.58 & 12.21 & 0.783 & 0.735 \\
KNN              & MAR & \textbf{14.21} & \textbf{6.75} & 0.797 & 0.760 \\
\rowcolor{blue!8}
AutoPrepAI       & MAR & 28.37 & 27.09 & \textbf{0.804} & \textbf{0.763} \\
\hline
Mean/Mode        & MNAR & 73.53 & 34.96 & 0.783 & 0.739 \\
Median/Mode      & MNAR & 81.59 & 47.94 & 0.783 & 0.735 \\
KNN              & MNAR & \textbf{60.13} & \textbf{31.32} & \textbf{0.797} & \textbf{0.756} \\
\rowcolor{blue!8}
AutoPrepAI       & MNAR & 73.53 & 34.96 & 0.783 & 0.739 \\
\hline
\end{tabular}
\end{table}

\subsection{End-to-End Pipeline Evaluation}

AutoPrepAI was compared against raw-minimal and fixed-rule baselines using
a downstream Random Forest classifier over 30 repeated stratified splits.
Preprocessing was fitted only on training splits to prevent leakage; mean
performance is reported with paired t-tests and Wilcoxon signed-rank tests.

\begin{table}[h]
\centering
\caption{End-to-End Evaluation (30 Repeated Runs)}
\label{tab:end_to_end_eval}
\renewcommand{\arraystretch}{1.5}
\setlength{\tabcolsep}{5pt}
\begin{tabular}{|>{\raggedright\arraybackslash}p{0.14\columnwidth}|
                   >{\centering\arraybackslash}p{0.12\columnwidth}|
                   >{\centering\arraybackslash}p{0.14\columnwidth}|
                   >{\centering\arraybackslash}p{0.14\columnwidth}|
                   >{\centering\arraybackslash}p{0.18\columnwidth}|}
\hline
\rowcolor{gray!20}
\textbf{Dataset} & \textbf{Metric} & \textbf{Raw} & \textbf{Fixed} & \textbf{AutoPrepAI} \\
\hline
\multirow{2}{*}{Adult}
  & Accuracy & \textbf{0.8538} & 0.8363 & 0.8514 \\
\cline{2-5}
  & F1$_w$   & \textbf{0.8499} & 0.8325 & 0.8468 \\
\hline
\multirow{2}{*}{Diabetes}
  & Accuracy & 0.5957 & 0.5935 & \textbf{0.6016}$^{*}$ \\
\cline{2-5}
  & F1$_w$   & 0.5401 & 0.5398 & \textbf{0.5549}$^{*}$ \\
\hline
\end{tabular}
\par\vspace{3pt}
\centering\footnotesize{$^{*}$ Statistically significant improvement ($p < 0.001$).}
\end{table}

AutoPrepAI outperformed fixed-rule preprocessing on both datasets but only
exceeded raw-minimal on Diabetes, where the gains were statistically significant
(Table~\ref{tab:end_to_end_eval}).

\subsection{Practitioner Feedback Survey}

To complement benchmark evaluation, we conducted a practitioner feedback
survey targeting ML engineers, data scientists and AI/ML researchers ($n{=}32$). Respondents evaluated AutoPrepAI based on
a system description and feature summary. Table~\ref{tab:survey_results}
summarizes the key findings.

\textbf{Reception.} 28 of 32 respondents (87.5\%) rated AutoPrepAI as
``Useful'' or ``Very Useful'' for ML/data preprocessing workflows, with
53.1\% selecting the highest rating.

\textbf{Explainability.} 93.8\% of respondents (30 of 32) rated the ability to see
the reason for each automated change as either ``Important'' or
``Critical.'' This is reinforced by the fact that 59.4\% reported having
previously had to undo changes made by an automated tool they could not
understand, confirming that explainability addresses a real practitioner
pain point rather than a theoretical preference.

\textbf{Interaction design.} The majority (53.1\%) preferred a combination
of interaction modes over committing to a single mode, validating
AutoPrepAI's three-mode design (prompt-based, checkbox-guided, and fully
automated). Only 2 respondents (6.2\%) preferred full automation.

\textbf{Semantic duplicate handling.} 84.4\% of respondents preferred the
flag-and-confirm approach over automatic removal, directly supporting the
human-in-the-loop design of the Duplicate Detection Agent.

\textbf{Limitations noted.}
Recurring concerns included LLM hallucination
risk, data leakage, API cost, and scalability --- consistent with
our conclusion in Section~\ref{sec:conclusion}. Feature requests included Python code export and unstructured/multimodal data support.

\begin{table}[h]
\centering
\caption{Practitioner Feedback Survey Summary ($n{=}32$)}
\label{tab:survey_results}
\renewcommand{\arraystretch}{1.5}
\setlength{\tabcolsep}{4pt}
\begin{tabular}{|>{\raggedright\arraybackslash}p{0.52\columnwidth}|
                   >{\centering\arraybackslash}p{0.16\columnwidth}|
                   >{\centering\arraybackslash}p{0.14\columnwidth}|}
\hline
\rowcolor{gray!20}
\textbf{Survey Question} & \textbf{Result} & \textbf{Share} \\
\hline
Overall usefulness rated ``Useful'' or ``Very Useful'' & 28 / 32 & 87.5\% \\
\hline
Explainability rated ``Critical'' or ``Important''     & 30 / 32 & 93.8\%  \\
\hline
Preferred combination of interaction modes             & 17 / 32 & 53.1\% \\
\hline
Prefer flag-and-confirm for duplicate handling         & 27 / 32 & 84.4\% \\
\hline
Logs would increase trust in automated decisions       & 30 / 32 & 93.8\% \\
\hline
Previously had to undo automated preprocessing changes & 19 / 32 & 59.4\% \\
\hline
\end{tabular}
\end{table}

\section{Conclusion}
\label{sec:conclusion}
AutoPrepAI is a modular multi-agent preprocessing framework combining
statistical profiling, DSPy intent classification, SBERT duplicate detection,
LLM inconsistency resolution, adaptive imputation, and outlier processing
within a chat-based interface. Agent-level results showed strong semantic duplicate recall on WDC,
safe inconsistency normalization on UCI Adult, and competitive feature selection
on Titanic. End-to-end evaluation showed statistically significant gains on
Diabetes, with dataset-dependent behavior on Adult. Practitioner
feedback ($n{=}32$) validated the system's core design decisions:
explainability, human-in-the-loop duplicate confirmation, and multi-mode
interaction each received strong support.
Despite these results, several limitations merit consideration.
First, semantic duplicate detection achieves high recall but moderate
precision (F1\,=\,0.485 on Computers), with false positives concentrated
among same-brand variants; human confirmation prevents silent data loss
but adds overhead on large datasets. Second, cloud-based LLM APIs
introduce latency, per-query cost, and external service dependency.
Third, end-to-end gains are dataset-dependent, concentrating on noisier
data. Fourth, while practitioners' feedback ($n{=}32$) confirms strong
demand for explainability, explanation quality has not been evaluated
through controlled human studies, leaving open questions about accuracy
and user trust calibration.

Future work will extend evaluation to additional datasets, assess scalability and explanation quality more systematically, and explore support for unstructured and multimodal data.

\section*{Acknowledgment}
The authors thank GitLab for source code hosting and version control.

\vspace{-4pt}
\balance
\bibliographystyle{unsrt}
\bibliography{references}

\end{document}